\documentclass[aps,physrev,preprint,superscriptaddress,nofootinbib,twocolumn,10pt]{revtex4-2}

\usepackage{graphicx}
\usepackage{dcolumn}
\usepackage{bm}
\usepackage{amssymb}
\usepackage{latexsym}
\usepackage{booktabs}
\usepackage{amsmath}
\usepackage{multirow}
\usepackage{url}

\usepackage{float}
\usepackage[colorlinks=true, linkcolor=red, citecolor=blue]{hyperref}

\usepackage[normalem]{ulem}
\usepackage{color}
\usepackage{array}
\usepackage{enumerate}
\usepackage{lineno}
\usepackage{acro}
\usepackage{cleveref}
\usepackage{orcidlink}

\usepackage[english]{babel}

\begin{document}


\title{Prospects for Probing Primordial Black Holes with Extended Mass Functions Using the 21-cm Forest One-Dimensional Power Spectrum}

\author{Qi Niu \orcidlink{0009-0007-1168-0928}}
\affiliation{Liaoning Key Laboratory of Cosmology and Astrophysics, College of Sciences, Northeastern University, Shenyang 110819, China}

\author{Meng-Lin Zhao \orcidlink{0009-0008-1003-9909}}
\affiliation{Department of Physics, Beihua University, Jilin 132013, China}

\author{Yue Shao \orcidlink{0000-0001-6620-2826}}
\affiliation{Department of Physics, Liaoning Normal University, Dalian 116029, China}

\author{Yidong Xu \orcidlink{0000-0003-3224-4125}}
\affiliation{State Key Laboratory of Radio Astronomy and Technology, National Astronomical Observatories,  Chinese Academy of Sciences, Beijing 100101, China}

\author{Sai Wang\orcidlink{0000-0001-6692-6859}}
\affiliation{School of Physics, Hangzhou Normal University, No.2318 Yuhangtang Road, Yuhang District, Hangzhou 311121, China}

\author{Xin Zhang \orcidlink{0000-0002-6029-1933}}\thanks{Corresponding author}\email{zhangxin@mail.neu.edu.cn}
\affiliation{Liaoning Key Laboratory of Cosmology and Astrophysics, College of Sciences, Northeastern University, Shenyang 110819, China}
\affiliation{National Frontiers Science Center for Industrial Intelligence and Systems Optimization, Northeastern University, Shenyang 110819, China}
\affiliation{MOE Key Laboratory of Data Analytics and Optimization for Smart Industry, Northeastern University, Shenyang 110819, China}

\begin{abstract}

Primordial black holes (PBHs) remain a viable dark-matter candidate in the low-mass window around $10^{15}$--$10^{18}\,\mathrm{g}$, where Hawking radiation can heat the intergalactic medium (IGM) and leave observable signatures in the redshifted 21-cm signal. We investigate the capability of future observations of the 21-cm forest one-dimensional (1D) power spectrum to constrain the abundance of low-mass PBHs. We incorporate Hawking-radiation energy injection into numerical simulations of the thermal history of the IGM and consider three representative extended PBH mass functions: critical-collapse, log-normal, and power-law distributions. We also consider a narrow log-normal distribution to facilitate comparison with existing constraints derived for monochromatic PBHs. Astrophysical uncertainties are quantified by adopting both weak and strong X-ray heating scenarios. Assuming the expected sensitivity of the SKA-Low AA$^\ast$ configuration, we derive projected $2\sigma$ upper limits on the fraction of dark matter in the form of PBHs $f_{\rm PBH}$ over the parameter space of these mass functions. For mass functions with substantial low-mass contributions, the 21-cm forest 1D power spectrum can constrain the PBH abundance to $f_{\rm PBH}\lesssim9.8\times10^{-10}$, while limits at the level of $\sim2.6\times10^{-5}$ remain achievable even in the presence of strong astrophysical heating. Our results demonstrate that the 21-cm forest provides a promising probe of low-mass PBHs and their mass distributions.

\end{abstract}

\maketitle

\section{Introduction}\label{sec:intro}

The nature of dark matter remains one of the most fundamental open questions in modern cosmology~\cite{Bertone:2004pz,Feng:2010gw}. Although a wide variety of particle candidates have been proposed, primordial black holes (PBHs) represent a particularly intriguing possibility because they can form in the early Universe without invoking new particles beyond the Standard Model~\cite{Carr:2020xqk,Carr:2021bzv,Green:2020jor}.  PBHs may originate from the gravitational collapse of large primordial density fluctuations, phase transitions, topological defects, or other nonstandard processes operating in the early Universe~\cite{Carr:1974nx,Carr:1975qj,Hawking:1981fz,Polnarev:1988dh,Carr:2021bzv}. These formation scenarios can give rise to a wide range of PBH abundances and mass distributions. Depending on their abundance and mass distribution, PBHs could account for a fraction or even the entirety of the dark matter component~\cite{Carr:2016drx,Carr:2021bzv}. Beyond their role as dark-matter candidates, PBHs have also been investigated in other early-Universe contexts, including the gravitational capture of magnetic monopoles by PBHs evaporating before BBN and the effects of superradiant instabilities of rotating PBHs on dark-matter production and the dark-radiation contribution to $\Delta N_{\rm eff}$~\cite{Stojkovic:2004hz,Zhang:2023tfv,Zhang:2023zmb,Press:1972zz,Brito:2015oca,Bernal:2022oha,Manno:2025dhw,Jia:2025vqn,Jia:2026psi}.

Over the past several decades, extensive efforts have been
devoted to constraining the abundance of PBHs across a broad
range of masses~\cite{Green:2020jor,Carr:2021bzv}. Existing constraints arise from a variety of observations, including Hawking-radiation signatures in X-ray and gamma-ray backgrounds, cosmic microwave background (CMB) anisotropies, gravitational microlensing surveys, and dynamical effects on astrophysical systems~\cite{Green:2020jor,Carr:2020xqk,Carr:2021bzv}.
In particular, recent hard X-ray observations with Insight-HXMT have been used to constrain the PBH abundance in the mass range of $10^{16}$--$10^{18}\,\mathrm{g}$~\cite{Yang:2024pfb}. Another approach is to search for individual PBH evaporation bursts: an all-sky search has been conducted with the Large High Altitude Air Shower Observatory (LHAASO), while the prospective sensitivities of LHAASO and the Cherenkov Telescope Array Observatory (CTAO) to such bursts have also been investigated~\cite{LHAASO:2025kyn,Yang:2024vij,Yang:2025uvf}.

Gravitational-wave observations provide another complementary avenue for probing PBHs. The first detection of gravitational waves from merging stellar-mass black holes by the LIGO-Virgo Collaboration renewed interest in the possibility that PBHs could contribute to the observed compact-binary merger population~\cite{LIGOScientific:2016aoc,Bird:2016dcv,Sasaki:2016jop}. More recently, pulsar timing array (PTA) collaborations have reported evidence for a stochastic gravitational-wave background in the nanohertz band~\cite{NANOGrav:2023gor,NANOGrav:2023hvm, EPTA:2023xxk,Zhu:2023gmx}. Complementarily, cross-correlations between future gravitational-wave catalogs and galaxy surveys such as the China Space Station Survey Telescope (CSST) have been proposed as a statistical approach to identify a PBH contribution to compact-binary merger populations through their clustering properties~\cite{Du:2026jtf}.

Despite these efforts, a viable dark-matter window remains for PBHs with masses near the evaporation threshold, around $10^{15}$--$10^{18}\,\mathrm{g}$. Developing complementary observational probes that can further explore PBHs in this mass window therefore remains an important objective.

One promising avenue is provided by the redshifted 21-cm line of neutral hydrogen~\cite{Furlanetto:2006jb,Pritchard:2011xb}. PBHs in the low-mass window emit Hawking radiation copiously~\cite{Hawking:1974rv}, continuously emitting photons and other Standard Model particles that inject energy into the surrounding intergalactic medium (IGM). The deposited energy modifies the thermal state of the gas, thereby affecting a variety of cosmological observables~\cite{Belotsky:2014twa,Clark:2016nst}. Because the redshifted 21-cm signal is highly sensitive to the thermal history of the IGM, 21-cm observations provide a powerful probe of exotic energy-injection processes, including those associated with PBH radiation. 

The potential of 21-cm cosmology as a probe of PBHs has been explored in several previous studies using both the global 21-cm signal and the three-dimensional 21-cm power spectrum~\cite{Mack:2008nv,Gong:2017sie,Clark:2018ghm,Mena:2019nhm,Saha:2021pqf,Halder:2021jiv,Zhao:2024jad,Zhao:2025ddy}. 
Among these observables, the 21-cm forest provides a complementary probe of the thermal state of diffuse neutral hydrogen. If radio-bright sources, such as radio-loud quasars or radio afterglows of high-redshift gamma-ray bursts, exist during the epoch of reionization (EoR), neutral structures along the line of sight can imprint narrow absorption features on their spectra, forming the so-called 21-cm forest~\cite{Carilli:2002ky,Furlanetto:2002ng,Furlanetto:2006dt,Xu:2009dr,Xu:2020uws}. Since the absorption optical depth depends directly on the spin temperature of the gas, heating processes can suppress the forest signal~\cite{Xu:2009dr,Xu:2010us,Ciardi:2012ik,Soltinsky:2024mzy}. Moreover, unlike the global 21-cm signal, which traces the mean thermal evolution of the Universe, and the conventional three-dimensional 21-cm power spectrum, which primarily probes statistical fluctuations on large scales, the 21-cm forest directly probes small-scale structure and the thermal state of the IGM along individual lines of sight~\cite{Shimabukuro:2014ava,Shimabukuro:2019gzu,Kadota:2020ybe,Shimabukuro:2022afm,Naruse:2024bnp,Shao:2025ohz,Naruse2026}. 

The one-dimensional (1D) power spectrum of the 21-cm forest quantifies the scale dependence of absorption fluctuations along a line of sight, providing information about both small-scale structure and the thermal state of the intergalactic medium~\cite{Shao:2023agv}. Building on this approach, a recent forecast study investigated the potential of future Square Kilometre Array (SKA) observations of the 21-cm forest 1D power spectrum to constrain energy injection from dark-matter annihilation and decay, as well as Hawking radiation from PBHs, assuming a monochromatic PBH mass distribution~\cite{Zhao:2025ekx}. 

Despite its considerable promise, the 21-cm forest has long been regarded as a challenging observable from both observational and theoretical perspectives. On the observational side, the detectability of the forest critically depends on the existence of sufficiently bright radio sources at high redshifts. To date, only 36 radio-loud quasars have been identified at redshifts $z>5.5$~\cite{Soltinsky:2024mzy}, with the highest confirmed redshift reaching only $z=7$~\cite{Banados:2024xds}. Recent studies based on physically motivated models have suggested that a detectable population of radio-loud quasars may extend to substantially higher redshifts~\cite{Niu:2024eyf,Zhang:2025vuu}, improving the prospects for future 21-cm forest observations.

On the theoretical side, the interpretation of the 21-cm forest is complicated by its simultaneous sensitivity to both small-scale structure and the thermal state of the IGM, which introduces significant parameter degeneracies in cosmological inference~\cite{Shao:2024owi}. Recent studies have shown that the 21-cm forest 1D power spectrum can effectively disentangle these effects and simultaneously constrain cosmological and astrophysical processes~\cite{Shao:2023agv}. Motivated by these advances, additional analysis techniques, including topological statistics~\cite{Shimabukuro:2025jkk}, wavelet transforms~\cite{Shimabukuro:2025equ}, and machine-learning-based methods~\cite{Sun:2024ywb,Patil:2025fxd}, have been developed to further exploit the rich information encoded in the forest signal. Matched-filtering approaches that incorporate information from the Lyman-$\alpha$ forest have also been proposed to robustly identify broad 21-cm forest troughs against noise and systematic residuals~\cite{Qin:2026mcb}.

At the same time, recent analyses of low-frequency observations of the high-redshift radio-bright source PSO J352.4034$-$15.3373 at $z=5.84$ have begun to place constraints on the 21-cm forest from real observational data. Using archival upgraded Giant Metrewave Radio Telescope observations of this source, the 21-cm forest 1D power spectrum was recently estimated, and the absence of a statistically significant detection was nonetheless used to constrain the thermal and ionization state of the neutral IGM at $z\approx5.6$~\cite{Soltinsky:2026yor}. The same observational data have also been analyzed through direct searches for intervening 21-cm absorption, yielding constraints on the 21-cm optical depth over $5.38<z<5.84$~\cite{Kongprachaya:2026evs}. These recent results mark an important step from theoretical predictions toward quantitative constraints based on real observational data, and highlight the potential of future facilities such as SKA to advance 21-cm forest observations~\cite{Dewdney:2009tmd,Braun:2015zta,2026arXiv260620366B,Cang:2026jgs}.
 
These developments motivate a more thorough investigation of the 21-cm forest as a probe of PBHs, whose constraining potential remains largely unexplored. Existing analyzes adopt the simplifying assumption of a monochromatic PBH mass distribution~\cite{Villanueva-Domingo:2021cgh,Zhao:2024jad,Zhao:2025ddy}, while realistic PBH formation scenarios generally predict extended mass functions~\cite{Carr:1975qj,Khlopov:1980mg,Dolgov:1992pu,Yokoyama:1998xd}. A systematic investigation incorporating realistic extended mass functions within the 21-cm forest framework is still lacking. Moreover, astrophysical uncertainties associated with X-ray heating during cosmic dawn and the EoR can significantly affect the thermal evolution of the IGM and thus influence the inferred PBH constraints~\cite{Zhao:2024jad,Zhao:2025ddy}. Quantifying the impact of these uncertainties is therefore essential for obtaining robust forecasts.

In this work, we investigate the capability of future 21-cm forest observations to constrain the abundance of PBHs through their impact on the thermal evolution of the IGM. We incorporate Hawking-radiation energy injection into numerical simulations of the thermal history of the Universe and compute the resulting 21-cm forest 1D power spectrum. We consider three representative extended PBH mass functions that arise from different formation scenarios, namely the critical-collapse~\cite{Yokoyama:1998xd,Niemeyer:1999ak,Carr:2017jsz}, log-normal~\cite{Dolgov:1992pu,Green:2016xgy,Carr:2017jsz}, and power-law distributions~\cite{Carr:1975qj,Carr:2017jsz}. 
To quantify the impact of astrophysical uncertainties, we further explore both weak and strong X-ray heating scenarios. In addition, we consider the narrow-width limit of the log-normal mass function with $\sigma_{\rm c}=0.01$ as an approximation to the monochromatic case and compare the resulting constraints with existing observational bounds. Adopting the expected sensitivity of SKA-Low AA$^\ast$~\cite{SKA:2018ckk,Braun:2019gdo}, we derive forecasted upper limits on the PBH abundance $f_{\rm PBH}$ over a broad range of parameter space. This work provides a systematic assessment of how extended PBH mass functions and astrophysical heating uncertainties affect future 21-cm forest constraints. Our results establish the 21-cm forest as a powerful and complementary probe of PBHs in the high-redshift Universe.

The remainder of this paper is organized as follows. In Section~\ref{sec:mf}, we introduce the PBH mass functions considered in this work, describe the Hawking-radiation energy injection, and present its impact on the thermal evolution of the IGM. In Section~\ref{sec:forest}, we describe the 1D 21-cm forest power spectrum together with our simulation methodology and numerical setup. Section~\ref{sec:forecast} presents the adopted noise model and Fisher matrix formalism used to forecast the sensitivity of future SKA-Low observations. We present and discuss our results in Section~\ref{sec:results}. Finally, our conclusions are summarized in Section~\ref{sec:conclusions}.

\section{Primordial black holes and their impact on the IGM}\label{sec:mf}
\subsection{PBHs and energy injection}
\label{sec:pbh}

In this work, we focus on PBHs in the mass range $10^{15}$--$10^{18}\,\mathrm{g}$, which can significantly alter the thermal history of the IGM through Hawking radiation. PBHs with masses below approximately $10^{15}\,{\rm g}$ would have completely evaporated by the present epoch and therefore cannot constitute a dark-matter component today. On the other hand, Hawking radiation becomes increasingly suppressed for more massive PBHs, resulting in a much weaker impact on cosmological observables.

Through Hawking radiation, PBHs continuously emit a variety of Standard Model particles\cite{Hawking:1971ei}. These primary particles subsequently undergo interactions, annihilations, and decays, producing secondary particles such as photons, electrons, positrons, and neutrinos. In this work, we consider photons and electron--positron pairs, since these are the dominant channels for energy transfer to the IGM. The particle spectra are computed using the publicly available code \texttt{BlackHawk}~\cite{Arbey:2019mbc,Auffinger:2020ztk,Arbey:2021mbl,Arbey:2026koc}. The corresponding energy injection rate per unit physical volume is given by~\cite{Mena:2019nhm,Saha:2021pqf,Cang:2021owu} 

\begin{equation}
\begin{split}
\left(\frac{{\rm d}E}{{\rm d}V\,{\rm d}t}\right)_{\rm inj}
=&\int_{M_{\min}}^{M_{\max}}
\frac{{\rm d}n_{\rm PBH}}{{\rm d}M_{\rm PBH}}(1+z)^3
\\
&\times\Bigg[
\int_{m_{\rm e}c^{2}}^{5\,{\rm GeV}}
\frac{{\rm d}^{2}N}{{\rm d}E\,{\rm d}t}
\Big|_{e^{\pm}}
(E-m_{\rm e}c^{2})\,{\rm d}E
\\
&\qquad+\int_{0}^{5\,{\rm GeV}}
\frac{{\rm d}^{2}N}{{\rm d}E\,{\rm d}t}
\Big|_{\gamma_{\rm ph}} E\,{\rm d}E
\Bigg]\,{\rm d}M_{\rm PBH}.
\end{split}
\label{eq:Einjtotal}
\end{equation}
where $\gamma_{\rm ph}$ and $e^\pm$ denote photons and electron--positron pairs, respectively, $m_e$ is the electron mass, and ${\rm d}n_{\rm PBH}/{\rm d}{M_{\rm PBH}}$ is the PBH mass function. 
The integration limits for $M_{\rm PBH}$ are set by the mass range of the adopted PBH mass function. For mass functions without explicitly specified mass limits, we perform the calculations for all PBHs included in the \texttt{BlackHawk} simulations; these simulations cover a mass range from approximately $10^{15}\,\mathrm{g}$ to $10^{20}\,\mathrm{g}$. This range excludes low-mass PBHs that have evaporated by the present epoch and focuses on those whose Hawking radiation can produce appreciable effects. 

Unlike the commonly used monochromatic approximation, realistic PBH formation scenarios generally predict extended mass distributions~\cite{Carr:1975qj,Dolgov:1992pu,Yokoyama:1998xd,Niemeyer:1999ak,Green:2016xgy,Carr:2017jsz}. Since the Hawking radiation power depends strongly on the PBH mass, the shape of the mass function can significantly affect the resulting energy injection history. We therefore consider three representative extended PBH mass functions, namely the critical-collapse, log-normal, and power-law distributions. These distributions are motivated by different theoretical scenarios and have been considered together in previous studies of PBH cosmological effects and observational constraints~\cite{Cang:2020aoo,Cang:2021owu,Zhou:2021ygz}.

If PBHs form through critical collapse near the threshold for black-hole formation, the resulting mass function exhibits an upper cutoff around the horizon mass together with a low-mass tail. In this case, the initial mass distribution is described by~\cite{Yokoyama:1998xd,Niemeyer:1999ak,Carr:2017jsz} 
\begin{equation}
\frac{{\rm d}n_{\rm PBH}}{{\rm d}M_{\rm PBH}}=A M_{\rm PBH}^{1.85}
\exp\left[
-\left(\frac{M_{\rm PBH}}{M_f}\right)^{2.85}
\right],
\end{equation}
where $M_f$ characterizes the cutoff mass scale.

If PBHs originate from a smooth and symmetric peak in the primordial curvature power spectrum, their initial mass distribution is expected to follow a log-normal form~\cite{Dolgov:1992pu,Green:2016xgy,Carr:2017jsz},
\begin{equation}
\frac{{\rm d}n_{\rm PBH}}{{\rm d}M_{\rm PBH}}=\frac{A}{\sqrt{2\pi}\sigma_{\rm c} M_{\rm PBH}^2}
\exp\left[
-\frac{\ln^2(M_{\rm PBH}/M_{\rm c})}
{2\sigma_{\rm c}^2}
\right], 
\end{equation}
where $M_{\rm c}$ denotes the characteristic mass and $\sigma_{\rm c}$ determines the width of the distribution.

If PBHs are produced from scale-invariant primordial density fluctuations, the resulting initial mass spectrum takes a power-law form~\cite{Carr:1975qj,Carr:2017jsz},
\begin{equation}
\frac{{\rm d}n_{\rm PBH}}{{\rm d}M_{\rm PBH}}=A M_{\rm PBH}^{\gamma-2},\, M_{\rm PBH} \in [M_{\rm min},M_{\rm max}].
\end{equation}
Here the power-law index is $\gamma=-2w/(1+w)$, where $w$ is the equation-of-state parameter of the cosmic fluid at the epoch of PBH formation. The case $\gamma=0$, corresponding to PBH formation at the matter-dominated era, requires a separate treatment~\cite{Carr:2017edp} and is therefore not considered here.

In the expressions above, $A$ denotes the normalization factor of the corresponding PBH mass function. Its value is determined by requiring that the total PBH mass density satisfies 
\begin{equation}
\int_{M_{\rm min}}^{M_{\rm max}}
M_{\rm PBH}
\frac{{\rm d}n_{\rm PBH}}{{\rm d}M_{\rm PBH}}
{\rm d}M_{\rm PBH}
=
f_{\rm PBH}\rho_{\rm DM},
\label{eq:rho_PBH}
\end{equation}
where $f_{\rm PBH}$ denotes the fraction of dark matter in the form of PBHs, and $\rho_{\rm DM}$ is the total dark matter density. The integration limits are determined by the mass range over which the PBH abundance is defined. We adopt the built-in PBH mass-function models and normalization procedures implemented in \texttt{BlackHawk}; further details can be found in Refs.~\citep{Arbey:2019mbc,Auffinger:2020ztk,Arbey:2021mbl,Arbey:2026koc}. 

\subsection{Thermal evolution of the IGM} \label{sec:thermal}

The Hawking radiation of PBHs continuously injects energy into the IGM, leading to additional heating of the gas. However, the injected energy is not deposited instantaneously. Instead, the deposition history depends on the interaction processes of the emitted particles during their propagation through the IGM. In this work, we account for this delayed energy deposition effect using the public code \texttt{DarkHistory}~\cite{Liu:2019bbm}, which is specifically designed to model such processes. The heating rate associated with PBH Hawking radiation can be written as 
\begin{equation} 
\epsilon_{\rm HR,h} = F_{\rm heat}(z) \left( \frac{{\rm d}E} {{\rm d}V {\rm d}t} \right)_{\rm inj}, 
\label{eq:HRheat} 
\end{equation} 
where $F_{\rm heat}(z)$ denotes energy deposition efficiency through heating processes at redshift $z$; this quantity is calculated by \texttt{DarkHistory} code based on well-established physical treatments~\cite{Liu:2019bbm}. 

In addition to the exotic heating induced by PBHs, astrophysical X-ray sources produced during cosmic dawn and the EoR also contribute to the thermal evolution of the IGM. Since the properties of early X-ray sources remain uncertain, X-ray heating constitutes one of the major uncertainties in 21-cm forest studies. Following the standard parameterization adopted in previous works, the X-ray emissivity $\epsilon_{\rm X}$ is given by 
\begin{equation} 
\frac{2\epsilon_{\rm X}} {3k_{\rm B}n_{\rm b}H(z)} = 5\times10^{4} f_{\rm X} \left( \frac{f_*}{0.1}  \frac{\left|{\rm d}f_{\rm coll}/{\rm d}z\right|}{0.01} \frac{1+z}{10} \right)\,{\rm K}, 
\label{eq:xray} 
\end{equation} 
where $n_{\rm b}$ is the baryon number density and $H(z)$ is the Hubble parameter at redshift $z$. The parameter $f_{\rm X}$ characterizes the X-ray production efficiency in the early Universe and is treated as a global normalized efficiency factor without intrinsic spatial or redshift dependence. The quantity $f_*$ denotes the star-formation efficiency, while $f_{\rm coll}$ is the fraction of matter collapsed into halos. In this work, we focus primarily on the uncertainty associated with $f_{\rm X}$, whereas $f_*$ and $f_{\rm coll}$ are adopted from previous theoretical estimates~\cite{Furlanetto:2006jb,Pritchard:2011xb}. The corresponding heating rate induced by X-rays is expressed as 
\begin{equation} 
\epsilon_{\rm X,{\rm h}} = f_{\rm heat}\epsilon_{\rm X}, 
\label{eq:xheat} 
\end{equation} 
where $f_{\rm heat}$ is the deposition efficiency for X-ray heating, as demonstrated in Refs.~\cite{Furlanetto:2006jb,Pritchard:2011xb}. 

\begin{figure}
    \includegraphics[width=\columnwidth]{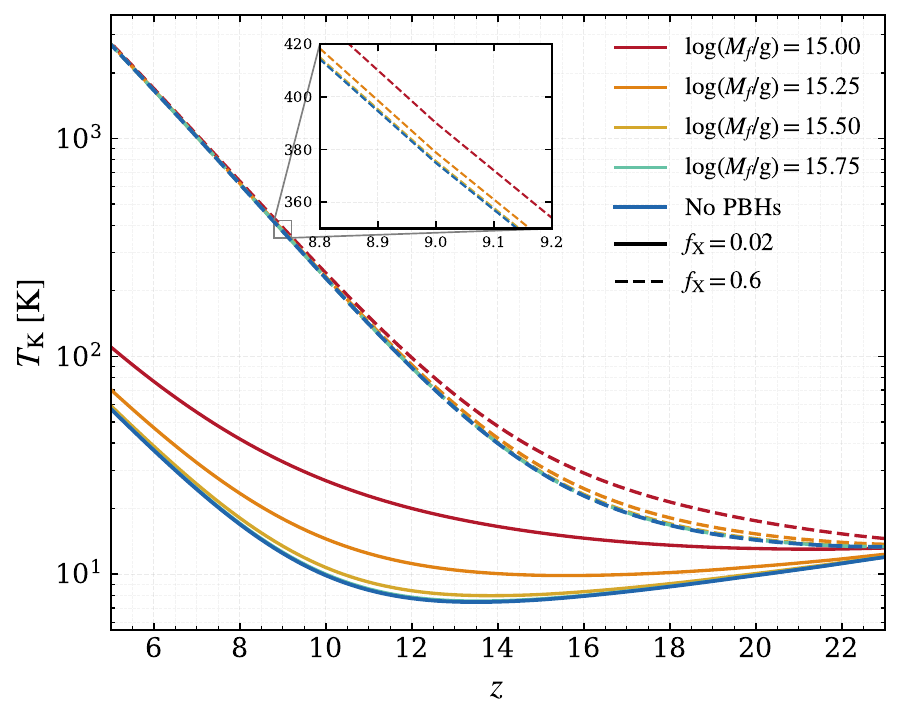}
    \caption{Evolution of $T_{\rm K}$ for different values of $M_f$ in the critical-collapse model. The colored curves correspond to different values of $M_f$, with the blue curve representing the baseline model without PBHs. Solid and dashed curves correspond to the weak and strong astrophysical X-ray heating scenarios with $f_{\rm X}=0.02$ and $0.6$, respectively. The inset shows an enlarged view of a selected region of the main panel, highlighting the small differences among the curves. The fraction of dark matter in the form of PBHs is fixed to $f_{\rm PBH}=10^{-8}$.
    }
    \label{fig:TIGM}
\end{figure}

Combining the heating and cooling processes due to PBH Hawking radiation, Compton scattering with the CMB, and astrophysical X-rays, the evolution equation for the kinetic temperature of the IGM can be written as~\cite{Facchinetti:2023slb} 
\begin{equation} 
\frac{{\rm d}T_{\rm K}}{{\rm d}z} = \frac{2} {3k_{\rm B}n_{\rm b}} \frac{{\rm d}t}{{\rm d}z} \left( \epsilon_{\rm HR,h} + \epsilon_{\rm C,h} + \epsilon_{\rm X,{\rm h}} \right) + \frac{2T_{\rm K}} {3n_{\rm b}} \frac{{\rm d}n_{\rm b}}{{\rm d}z}, 
\label{eq:Tk} 
\end{equation} 
where ${\rm d}t/{\rm d}z = -1/ [H(z)(1+z)]$, with $t$ being the cosmic time corresponding to redshift $z$, and $\epsilon_{\rm C,h}$ denotes the volumetric heating or cooling rate of the baryonic gas due to Compton scattering with the CMB. Fig.~\ref{fig:TIGM} shows the evolution of $T_{\rm K}$ for different values of $M_{f}$ in the critical-collapse model, illustrating the impact of the PBH mass distribution and X-ray heating on the thermal evolution of the IGM. We adopt the critical-collapse model as a representative example to demonstrate the effect of PBH heating on the $T_{\rm K}$. The  log-normal and power-law models are expected to exhibit qualitatively similar trends, although the magnitude of the heating effect depends on the corresponding mass-function parameters. As $M_f$ decreases, the Hawking radiation power increases rapidly, which raises the IGM temperature. PBH-induced heating is more distinguishable in the weak X-ray heating scenario, whereas a large $f_{\rm X}$ partially mimics the dependence on the PBH mass distribution. This illustrates the degeneracy between PBH heating and the uncertain astrophysical X-ray heating.

\section{The 21-cm forest signals}\label{sec:forest}

\subsection{Simulation methodology and setup}\label{sec:sim}
To model the thermal and ionization history of the IGM and to generate mock 21-cm forest signals, we adopt a multi-scale simulation strategy~\cite{Shao:2023agv,Sun:2024ywb}. First, we use \texttt{21cmFAST}~\cite{Mesinger:2010ne} to generate large-scale reionization lightcones, which provide the evolution of the ionization field, density field, and IGM thermal history at relatively low resolution. These outputs are then used as inputs for a higher-resolution treatment that resolves small-scale structures relevant for the 21-cm forest. 

In the \texttt{21cmFAST} simulations, we adopt a box size of $\mathrm{BOX\_LEN}=256\, {\rm Mpc}$ and a grid resolution of $\mathrm{HII\_DIM}=128$. The exotic energy injection from PBH Hawking radiation is consistently included in the evolution equations. The cosmological parameters are set to $\Omega_{\mathrm{m}}=0.30964$, $\Omega_{\mathrm{b}}=0.04897$, $h=0.6766$, $\sigma_{8}=0.8102$, and $n_{\mathrm{s}}=0.9665$. The main astrophysical parameters governing star formation and ionization are $\mathrm{F\_STAR10}=-1.3$, $\mathrm{ALPHA\_STAR}=0.5$, $\mathrm{F\_ESC10}=-1.0$, $\mathrm{ALPHA\_ESC}=-0.5$, $\mathrm{M\_TURN}=8.7$, $\mathrm{ION\_Tvir\_MIN}=4.69897$, and $\mathrm{t\_STAR}=0.5$. The X-ray source spectrum is characterized by $\mathrm{X\_RAY\_SPEC\_INDEX}=1.0$ and $\mathrm{NU\_X\_THRESH}=500$. In addition, inhomogeneous recombinations, mass-dependent ionizing efficiency, mini-halos, and spin-temperature fluctuations are enabled. For each PBH mass distribution considered in this work, we perform a separate \texttt{21cmFAST} simulation using the same initial conditions throughout, ensuring a consistent comparison of their effects on the reionization history. 

Small-scale structures are vital to correctly evaluate the 21-cm forest signals~\cite{Furlanetto:2002ng,Xu:2010us,Naruse2026}, particularly the cold and moderately overdense gas surrounding minihalos and filaments~\cite{Xu:2010us,zhang2026temperature}. To resolve the small-scale structure relevant for the 21-cm forest, we further perform high-resolution simulations in a cubic volume of $(2\,{\rm Mpc})^3$, which is discretized into $500^3$ cells, corresponding to a spatial resolution of approximately $4\,{\rm kpc}$. For each set of model parameters, we construct five high-resolution boxes associated with neutral regions identified in the corresponding large-scale \texttt{21cmFAST} simulation. These boxes are concatenated along the line-of-sight direction to form a rectangular volume with dimensions of $500\times500\times2500$ cells, corresponding to a comoving size of $2\times2\times10\, {\rm Mpc}^3$. Assuming an observational frequency resolution of $1 {\rm kHz}$, we convert it into the corresponding comoving line-of-sight interval at the redshift of interest and rebin the data along the line of sight. The resulting volume is used to compute the 21-cm forest 1D power spectrum.

Our methodology closely follows that of Refs.~\cite{Shao:2023agv,Zhao:2025ekx}. In the small-scale simulation, the abundance of dark matter halos is computed using the conditional halo mass function~\cite{Press:1973iz,Cooray:2002dia,Zentner:2006vw}:
\begin{equation} 
\begin{split} 
\frac{{\rm d} n_{\rm h}(M_{\rm h}|\delta_0,M_0;z)}{{\rm d} M_{\rm h}} &= \sqrt{\frac{1}{2 \pi}} \frac{\bar{\rho}_{\rm m,0}(1+\delta_0)}{M_{\rm h}} \left|\frac{{\rm d}\sigma^2(M_{\rm h})}{{\rm d} M_{\rm h}}\right| \\ &\times \frac{\delta_{\rm c}(z)-\delta_0} {\left[\sigma^2(M_{\rm h})-\sigma^2(M_0)\right]^{3/2}} \\ &\times \exp\left[ -\frac{\left(\delta_{\rm c}(z)-\delta_0\right)^2} {2\left[\sigma^2(M_{\rm h})-\sigma^2(M_0)\right]} \right], 
\label{eq:HMF_CDM} 
\end{split} 
\end{equation} 
where $M_{\rm h}$ is the halo mass, $\delta_0$ and $M_0$ denote the overdensity and mass scale associated with the large-scale simulation cell, respectively, $\bar{\rho}_{\rm m,0}$ is the present-day mean matter density, and $\sigma^2(M_{\rm h})$ is the variance of density fluctuations smoothed on mass scale $M_{\rm h}$. The quantity $\delta_{\rm c}(z)$ is the critical overdensity for collapse extrapolated to the present time. The density field from \texttt{21cmFAST} provides the initial environmental conditions for the conditional halo mass function, which is used to determine the abundance of low-mass halos in each high-resolution region. The halos are then randomly distributed within the corresponding region according to the conditional mass function.

We consider halos in the mass range \(10^{5}M_\odot \leq M \leq M_4\), where \(M_4\) denotes the halo mass corresponding to the atomic cooling threshold, \(T_{\rm vir}\sim10^{4}\,{\rm K}\). Halos below this threshold are assumed not to form efficient stars and therefore do not contribute significantly to reionization.

Once the halo population is generated, we model the gas density and temperature profiles in and around each halo. Inside the virial radius, the dark matter density follows the Navarro–Frenk–White profile~\cite{Navarro:1995iw,Navarro:1996gj,Makino:1997dv,Barkana:2002bm}, while the gas is assumed to be in hydrostatic equilibrium with the dark matter distribution~\cite{Xu:2010us}. The central gas density is determined by normalizing the total baryonic mass of the halo to the cosmic mean baryon fraction. Outside the virial radius, the gas density profile is calculated using an infall model based on excursion set theory~\cite{Barkana:2002bm}. The resulting high-resolution density field is normalized so that its volume-averaged density matches that of the corresponding large-scale simulation cell.

The background IGM thermal history obtained from \texttt{21cmFAST}, including the heating associated with PBH Hawking radiation, is incorporated into the small-scale model. Inside the virial radius, the gas kinetic temperature $T_{\rm K}$ is set to the halo virial temperature $T_{\rm vir}$. Outside the virial radius, the temperature accounts for adiabatic heating associated with local overdensities, together with the background IGM heating. Following Ref.~\cite{Shao:2023agv}, the temperature of the surrounding gas is taken to be the larger of the locally adiabatic heating temperature and the background-heated IGM temperature.

Within each selected neutral region, the local hydrogen ionization fraction is calculated assuming collisional ionization equilibrium, using the local gas density and kinetic temperature. The hydrogen spin temperature $T_{\rm S}$ is assumed to be strongly coupled to $T_{\rm K}$ through the Wouthuysen--Field effect, such that $T_{\rm S}\simeq T_{\rm K}$. In calculating the 21-cm optical depth, we account for the velocity gradient associated with the Hubble expansion and neglect peculiar velocities, following Ref.~\cite{Shao:2023agv}.

The heating channels include astrophysical X-ray heating and additional energy injection from PBH Hawking radiation. To characterize astrophysical uncertainties, we parameterize the X-ray heating efficiency using $f_{\rm X}$ in Eq.~\eqref{eq:xray}. HERA observations provide a $95\%$ credible interval of $15.6\,{\rm K}<\overline{T}_{\rm S}<656.7\,{\rm K}$ for the mean spin temperature at $z=7.9$~\cite{HERA:2022wmy}. Based on the thermal-history models considered in Ref.~\cite{Shao:2024owi}, we adopt $f_{\rm X}=0.02$ and $f_{\rm X}=0.6$ as representative benchmarks for weak and strong X-ray heating, respectively. Although these benchmark values are motivated by existing constraints on the thermal state of the IGM, the relationship between the spin temperature and $f_{\rm X}$ is model-dependent, and this mapping does not account for additional heating from PBH Hawking radiation. We use these two scenarios to quantify the impact of astrophysical uncertainties on PBH constraints. Finally, we note that the coupling between astrophysical X-ray heating and PBH-induced exotic heating represents a major source of degeneracy in the thermal history of the IGM. Breaking this degeneracy will likely require multi-probe analyzes with future observations.

\subsection{21-cm forest 1D power spectrum} \label{sec:1dps} 

\begin{figure}
    \includegraphics[width=\columnwidth]{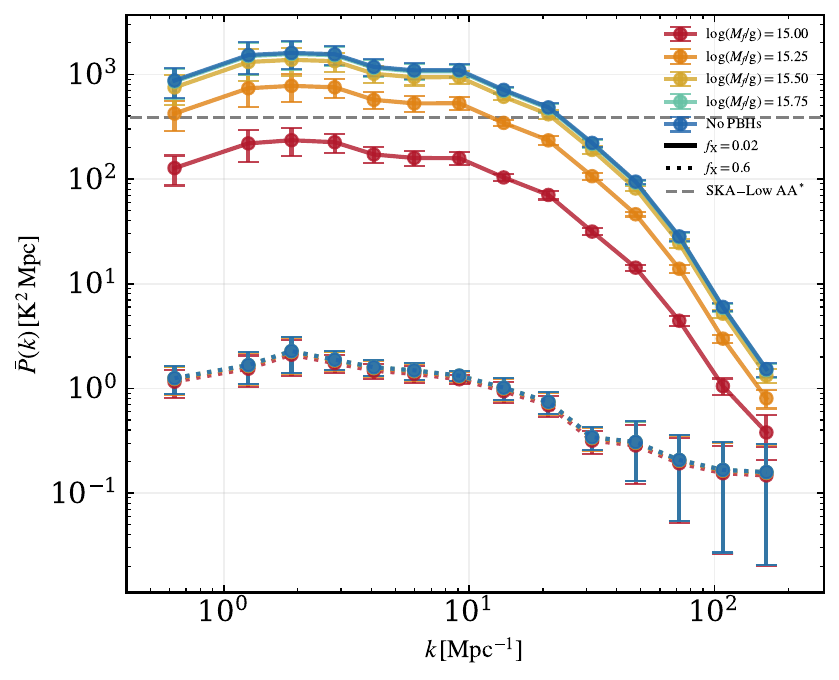}
    \caption{Mean 1D power spectra of the 21-cm forest averaged over 10 neutral segments for different values of $M_f$ in the critical-collapse model.  The error bars represent the sampling uncertainty, as described by Eq.~\eqref{eq:sigmasam}. The expected instrumental thermal noise of the SKA-Low AA$^\ast$ configuration, described by Eq.~\eqref{eq:sigmains}, is shown by the dashed curves. The colored curves correspond to different values of $M_f$, with the blue curve representing the baseline model without PBHs. Solid and dotted curves correspond to the weak and strong astrophysical X-ray heating scenarios with $f_{\rm X}=0.02$ and $0.6$, respectively. The inset shows an enlarged view of a selected region of the main panel, highlighting the small differences among the curves. The fraction of dark matter in the form of PBHs is fixed to $f_{\rm PBH}=10^{-8}$.} 
    \label{fig:1DPS}
\end{figure}

The 1D power spectrum of the 21-cm forest provides a powerful statistical tool for characterizing absorption features over a wide range of scales. It is defined as~\cite{Morales:2003vn,McQuinn:2005hk,2012ApJ...753...81P,Thyagarajan:2020nch} 
\begin{equation} 
P(k)=\frac{|\widetilde{\delta T}(k)|^2}{\Delta r}, 
\label{eq:1dps} 
\end{equation} 
where $k$ is the wavenumber, $\Delta r$ denotes the comoving length of the line of sight used to compute the autocorrelation, and $\widetilde{\delta T}(k)$ is the Fourier transform of the differential brightness temperature field $\delta T(r)$. Along the line of sight, the differential brightness temperature $\delta T(r)$ is equivalently expressed as a function of redshift, $\delta T_{\rm b}(z)$, and can be approximated by~\cite{Furlanetto:2006jb,Pritchard:2011xb} 
\begin{equation}
\begin{aligned}
    \delta T_{\rm b}(z)
    &\approx 0.0085~x_{\rm HI}(z)[1+\delta(z)](1+z)^{1/2} \\
    &\quad\times
    \left[
    \frac{T_{\rm S}(z)-T_{\gamma}(z)}
    {T_{\rm S}(z)}
    \right]
    \left[\frac{H(z)}{{\rm d}v_r/{\rm d}r + H(z)}
    \right] \\
    &\quad\times
    \left(\frac{\Omega_{\rm b}h^2}{0.022}\right)
    \left(\frac{0.14}{\Omega_{\rm m}h^2}\right)^{1/2}
    \,{\rm K}\,.
\end{aligned}
\label{eq:brightness_tem}
\end{equation}
where $x_{\rm HI}$ is the neutral hydrogen fraction, $\delta$ is the gas overdensity, $T_{\rm S}$ is the spin temperature, and $v_r$ denotes the line-of-sight peculiar velocity. The effective background radiation temperature $T_\gamma$ can receive contributions from both the CMB and additional radio sources. In this work, we focus on the 21-cm forest signal against a radio-loud background source, whose brightness temperature is denoted by $T_{\rm point}$ and defined in Eq.~\eqref{eq:Tpoint}. The spin temperature is determined by the competition between radiative coupling to the CMB, collisional coupling to the kinetic temperature of the gas, and Ly$\alpha$ coupling through the Wouthuysen--Field effect~\cite{Furlanetto:2006jb,Pritchard:2011xb}. In particular, Ly$\alpha$ scattering couples the spin temperature to the kinetic temperature of the IGM, thereby allowing the thermal state of the gas to affect the 21-cm forest signal. The spin temperature and other IGM properties are obtained using \texttt{21cmFAST}~\cite{Mesinger:2010ne} The brightness temperature of the background source is given by 
\begin{equation} 
T_{\rm point}(z) = (1+z) \frac{c^2}{2k_{\rm B}\nu^2} \frac{S_{\rm obs}(\nu)} {\Omega}, 
\label{eq:Tpoint} 
\end{equation} 
where $\nu$ is the redshifted 21-cm frequency, $S_{\rm obs}$ is the flux density of the background source, and $\Omega=\pi\left(\theta/{2}\right)^2$ is the beam solid angle. Here $\theta=1.22\lambda/D$ denotes the angular resolution corresponding to the observing wavelength $\lambda$ and the maximum baseline $D$. Throughout this work, we specify the flux density at 150 MHz, $S_{150}$, and assume a power-law spectrum for the background source as~\cite{Thyagarajan:2020nch} 
\begin{equation} 
S_{\rm obs}(\nu) = S_{150} \left( \frac{\nu}{\nu_{150}} \right)^{\zeta}, 
\label{eq:Spoint} 
\end{equation} 
where we adopt a spectral index of $\zeta=-1.05$~\cite{Carilli:2002ky}. Motivated by observations of radio-loud quasars at $z\gtrsim6$, whose flux densities can reach tens of mJy, we adopt a fiducial value of $S_{150}=10\,{\rm mJy}$. Given the thermal history obtained in Section~\ref{sec:thermal}, the corresponding spin temperature and density fields are first generated with \texttt{21cmFAST}. The resulting outputs are subsequently used as background conditions for higher-resolution small-scale simulations, which are then used to compute the 21-cm forest 1D power spectra. Fig.~\ref{fig:1DPS} shows the resulting 1D power spectra for different values of $M_f$ in the critical-collapse model. This example illustrates how variations in the PBH mass distribution and the strength of X-ray heating affect the 21-cm forest signal. A detailed description of the noise model is presented in Section~\ref{sec:noise}.

\section{Forecast methodology}\label{sec:forecast}

\subsection{Noise model} \label{sec:noise} 
To forecast the detectability of the 21-cm forest signal, we consider future observations with SKA-Low. Since the construction timeline for the full SKA-Low AA4 configuration has not yet been determined, we adopt the proposed SKA-Low AA$^\ast$ configuration as our fiducial instrument. For simplicity, instrumental beam effects, foreground contamination, and radio-frequency interference are not included in the present analysis. A realistic treatment of these effects will be essential for establishing the 21-cm forest as a precision cosmological probe, and will be investigated in future work. Nevertheless, since our primary goal is to assess the relative impact of different PBH mass functions and astrophysical heating scenarios, these simplifications are not expected to qualitatively affect our conclusions.

In our calculation, the uncertainty in the 1D power spectrum consists of two components: instrumental thermal noise $\sigma_{\rm ins}$, and sampling variance $\sigma_{\rm sam}(k)$, arising from the finite number of available lines of sight. The total uncertainty is therefore given by~\cite{Shao:2023agv,Zhao:2025ekx} 
\begin{equation} 
{\sigma_{\rm tot}}(k) =\sqrt{ {\sigma_{\rm ins}}^2 + {\sigma_{\rm sam}}^2(k) }. 
\label{eq:sigmatot} 
\end{equation} 
The instrumental thermal noise can be written as 
\begin{equation} 
{\sigma_{\rm ins}} = \frac{1}{\sqrt{N_{\rm s}}} \left(\frac{\lambda_z^2T_{\rm sys}} {A_{\rm eff}\Omega} \right)^2 \frac{\Delta r} {\delta\nu\,\delta t} , 
\label{eq:sigmains} 
\end{equation} 
where $N_{\rm s}$ is the number of 1D power spectrum measurements on different neutral segments of comoving length $\Delta r$, $\lambda_z$ is the redshifted wavelength of the 21-cm line, $T_{\rm sys}$ is the system temperature, $A_{\rm eff}$ is the effective collecting area, $\Omega$ denotes the beam solid angle, $\delta\nu$ is the frequency resolution, and $\delta t$ is the integration time. For the SKA-Low AA$^\ast$ configuration considered in this work, we adopt $A_{\rm eff}/T_{\rm sys}=326.97\,{\rm m}^2\,{\rm K}^{-1}$. This value is obtained by first interpolating the tabulated values in Ref.~\cite{Braun:2019gdo} at $142\,{\rm MHz}$ to obtain $A_{\rm eff}/T_{\rm sys}=545.3\,{\rm m}^2\,{\rm K}^{-1}$ for the AA4 configuration, and then rescaling it by the station-number ratio 307/512. The frequency $142\,{\rm MHz}$ corresponds to the 21-cm line at $z=9$, which is the redshift adopted for the background radio source in our analysis. Following the setup of Refs.~\cite{Shao:2023agv,Zhao:2025ekx}, we assume a frequency resolution of $\delta\nu=0.56\,{\rm MHz}$ and an integration time of $\delta t=100\,{\rm h}$. 

In our calculations, we adopt $N_{\rm s}=10$ and randomly select 10 line-of-sight segments from the high-resolution simulation volume, which provides $500\times500$ candidate segments, each spanning a comoving length of $\Delta r=10\,\mathrm{Mpc}$. The choice of $N_{\rm s}=10$ is motivated by a fiducial observational scenario for SKA-Low AA$^\ast$. Given the observational challenges of identifying sufficiently bright radio-loud quasars at very high redshifts, detecting even a single suitable background source would already represent a favorable observational outcome. We therefore consider an observational scenario in which a single background source at $z=9$ is detected, and assume that 10 usable neutral IGM segments can be identified along its line of sight. We compute the 1D power spectrum for each selected segment and obtain the final power spectrum by averaging the 10 measurements. The $k$-range is divided into 14 logarithmically spaced bins. This approach provides a computationally feasible estimate of the sampling uncertainty without requiring a substantially larger simulation volume. We note that the selected segments may not be fully statistically independent because they are drawn from the same simulation box. 

The finite number of lines of sight introduces an intrinsic sampling variance, which we estimate as

\begin{equation}
{\sigma_{\rm sam}}(k) = \frac{\sigma_{\rm 1D}(k)} {\sqrt{N_m(k)\,N_{\rm s}}},
\label{eq:sigmasam}
\end{equation}
where $\sigma_{\rm 1D}(k)$ denotes the standard deviation of the 1D power spectrum measured from a single line of sight, and $N_m(k)$ is the number of independent modes in each $k$-bin for a single measurement. The estimation of $\sigma_{\rm 1D}(k)$ follows the method described in Ref.~\cite{Shao:2023agv}.

\subsection{Fisher matrix formalism}
To quantify the constraining power of future SKA-Low AA$^\ast$ observations, we employ the Fisher information matrix formalism based on the 21-cm forest 1D power spectrum. Assuming Gaussian-distributed measurement uncertainties, the Fisher matrix can be written as 
\begin{equation} 
F_{ij} = \sum^{k} \frac{1} {\sigma_{\rm tot}^2(k)} \frac{\partial P(k)} {\partial \theta_i} \frac{\partial P(k)} {\partial \theta_j}, 
\label{eq:fisher} 
\end{equation} 
where $P(k)$ is the 21-cm forest 1D power spectrum evaluated at the wavenumber $k$, $\sigma_{\rm tot}(k)$ is the corresponding total uncertainty defined in Eq.~(\ref{eq:sigmatot}), and $\theta_i$ and $\theta_j$ denote model parameters.
The covariance matrix is then approximated by the inverse Fisher matrix, $\mathbf{C}= \mathbf{F}^{-1}$, from which the projected $1\sigma$ uncertainty on each parameter is obtained as $\sigma(\theta_i) = \sqrt{(\mathbf{F}^{-1})_{ii}}$. We perform Fisher analysis separately for each fixed choice of parameters that describe the PBH mass function. We adopt $f_{\rm PBH}=0$ as the fiducial model, corresponding to the absence of PBHs. In each calculation, only $f_{\rm PBH}$ is varied, while the mass-function parameters are fixed. The resulting limits should therefore be interpreted as conditional constraints on $f_{\rm PBH}$ for a specified PBH mass function. We report projected $2\sigma$ upper limits to facilitate comparison with existing PBH constraints, which are commonly presented at the $2\sigma$ level. These limits are obtained by multiplying the Fisher-estimated $1\sigma$ uncertainty on $f_{\rm PBH}$ by a factor of two under the Gaussian Fisher approximation.

Although the PBH-induced suppression is smaller than the measurement uncertainty in individual $k$ bins in the presence of strong X-ray heating, as shown in Fig.~\ref{fig:1DPS}, we can still place statistical constraints on $f_{\rm PBH}$ by combining the information from the full 1D power spectrum. The Fisher-matrix analysis therefore allows us to quantify the sensitivity of SKA-Low AA$^\ast$ to the PBH abundance even when the suppression is not directly detectable in any individual $k$ bin.

\section{Results and discussion}
\label{sec:results}

\begin{figure}[htbp]
\centering
\includegraphics[width=\columnwidth]{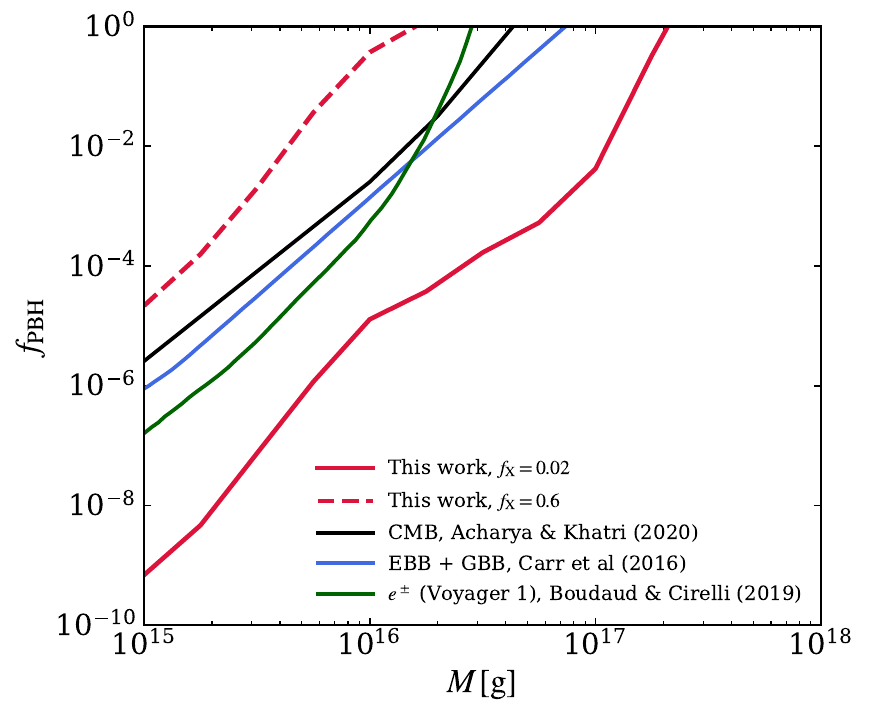}
\caption{Comparison of the projected $2\sigma$ upper limits on the fraction of dark matter in the form of PBHs $f_{\rm PBH}$ obtained in this work with existing constraints. The red curves show the projected constraints obtained in this work, with solid and dashed styles corresponding to the weak and strong astrophysical X-ray heating scenarios with $f_{\rm X}=0.02$ and $0.6$, respectively. The black, blue, and green curves show representative constraints from CMB observations~\cite{Acharya:2020jbv}, the Galactic and extragalactic $\gamma$-ray backgrounds~\cite{Carr:2016drx}, and Voyager 1 $e^\pm$ measurements~\cite{Boudaud:2018hqb}, respectively. For the curves labeled ``This work", we adopt the results for the log-normal mass function with $\sigma_{\rm c}=0.01$ to approximate the monochromatic case.}
\label{fig:monoc}
\end{figure}

We first compare our projected constraints with existing observational limits in the monochromatic approximation. For this purpose, we adopt a narrow log-normal mass function with $\sigma_{\rm c}=0.01$, which provides a close approximation to a monochromatic distribution. Figure~\ref{fig:monoc} shows the projected $2\sigma$ upper limits on $f_{\rm PBH}$ obtained from future SKA-Low AA$^\ast$ observations, together with representative constraints from the CMB, Galactic and extragalactic $\gamma$-ray backgrounds, and Voyager 1 $e^\pm$ measurements. Under weak astrophysical X-ray heating, the 21-cm forest 1D power spectrum can provide more stringent constraints on the PBH abundance than existing observational probes, with the strongest constraint obtained at the lowest mass considered, $M_{\rm c}=10^{15}\,\mathrm{g}$, yielding a projected $2\sigma$ upper limit of $f_{\rm PBH}\lesssim6.9\times10^{-10}$. 

\begin{figure}[htbp]
\centering
\includegraphics[width=\columnwidth]{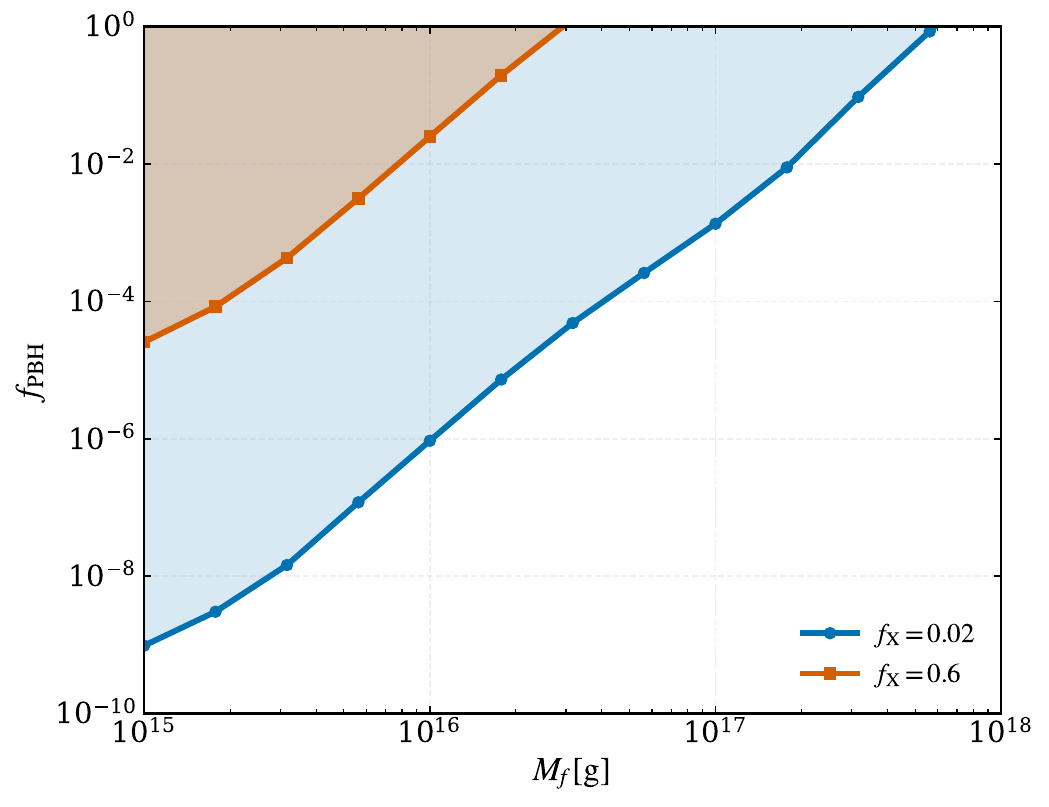}
\caption{Projected $2\sigma$ upper limits on the fraction of dark matter in the form of PBHs $f_{\rm PBH}$ as a function of the cutoff mass $M_f$ for the critical-collapse mass function. The shaded regions above the curves indicate the parameter space that could be ruled out at the projected $2\sigma$ level. The blue and orange curves correspond to the weak and strong astrophysical X-ray heating scenarios with $f_{\rm X}=0.02$ and $0.6$, respectively. Stronger astrophysical heating weakens the projected constraints by partially masking the heating signature induced by Hawking radiation.}
\label{fig:collapse}
\end{figure}

The projected constraints for the critical-collapse mass function are shown in Fig.~\ref{fig:collapse}. 
Compared with the monochromatic approximation, the critical-collapse distribution possesses both a finite mass dispersion and a pronounced low-mass tail, while the characteristic mass is determined by $M_f$. For small values of $M_f$, the PBH population contains a larger fraction of low-mass PBHs that emit Hawking radiation much more efficiently, resulting in stronger heating of the IGM and a correspondingly stronger suppression of the 21-cm forest signal. Consequently, the projected upper limits on the PBH abundance become significantly tighter. In the most optimistic heating scenario ($f_{\rm X}=0.02$), we obtain a projected upper limit of $f_{\rm PBH}\lesssim9.8 \times 10^{-10}$ when $M_f\sim10^{15}\,$g. Even in the strong X-ray heating case ($f_{\rm X}=0.6$), the projected limit remains at the level of $f_{\rm PBH}\lesssim 2.6\times10^{-5}$. As $M_f$ increases, the low-mass component gradually disappears, the Hawking radiation becomes weaker, and the projected constraints degrade accordingly.

\begin{figure*}[!htbp]
\centering
\includegraphics[width=\textwidth]{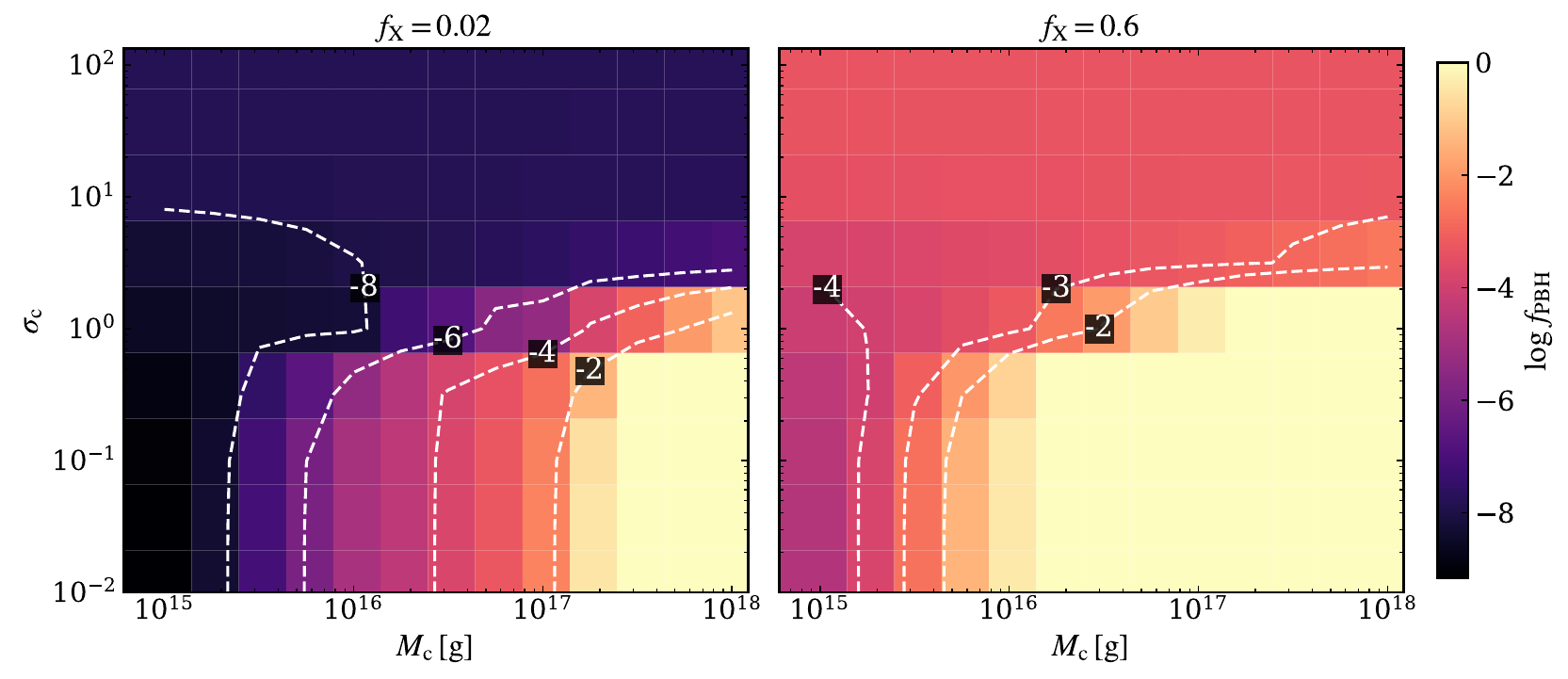}
\caption{Projected $2\sigma$ upper limits on the fraction of dark matter in the form of PBHs $f_{\rm PBH}$ for the log-normal mass function.  The left and right panels correspond to the weak and strong astrophysical X-ray heating scenarios with $f_{\rm X}=0.02$ and $0.6$, respectively. The color scale represents the projected upper limit on $f_{\rm PBH}$, with larger values indicating weaker constraints.}
\label{fig:lognormal}
\end{figure*}

The projected constraints for the log-normal mass function are shown in Fig.~\ref{fig:lognormal}. The characteristic mass $M_{\rm c}$ determines the typical PBH mass and therefore largely controls the strength of Hawking radiation. As expected, the projected constraints become progressively weaker with increasing $M_{\rm c}$. For characteristic masses near $10^{15}\,$g, the projected upper limits reach $\sim 6.9\times 10^{-10}$ for narrow mass functions and remain below $\sim 1.7\times 10^{-8}$ even for broad distributions when $f_{\rm X}=0.02$. In the strong-heating scenario, the corresponding limits weaken to approximately $2.2 \times 10^{-5}$ and $4.4 \times 10^{-4}$, respectively. Interestingly, for large characteristic masses ($M_{\rm c}\sim10^{18}\,$g), increasing the width $\sigma_{\rm c}$ substantially improves the projected constraints because the broader mass distribution contains a larger population of low-mass PBHs that dominate the total Hawking radiation.

\begin{figure*}[!htbp]
\centering
\includegraphics[width=\textwidth]{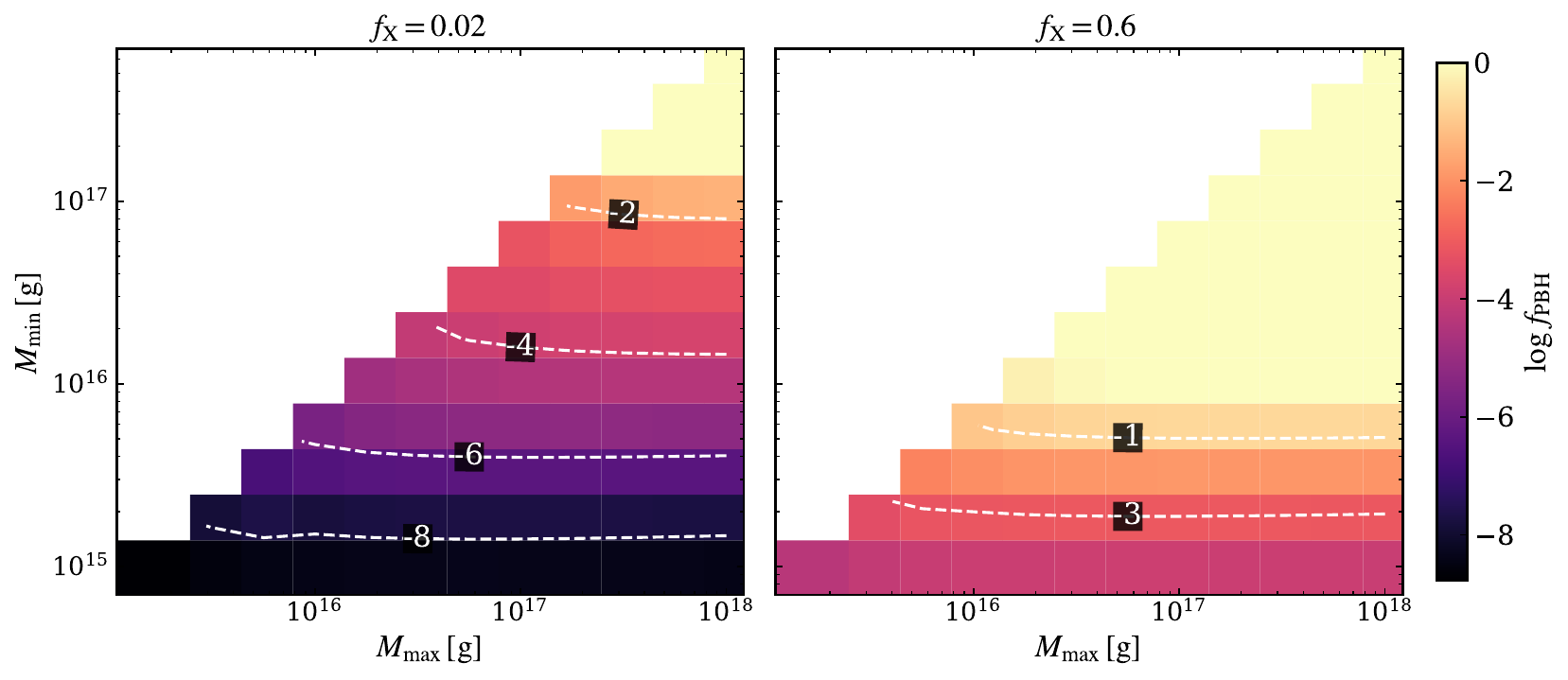}
\caption{Projected $2\sigma$ upper limits on the fraction of dark matter in the form of PBHs $f_{\rm PBH}$ for the power-law mass function. The power-law index is fixed at $\gamma=-0.5$, corresponding to PBH formation during a radiation-dominated era. The left and right panels correspond to the weak and strong astrophysical X-ray heating scenarios with $f_{\rm X}=0.02$ and $0.6$, respectively. The color scale shows the projected upper limit on $f_{\rm PBH}$, with larger values indicating weaker constraints.
}
\label{fig:powerlaw_gamafixed}
\end{figure*}

\begin{figure*}[!htbp]
\centering
\includegraphics[width=\textwidth]{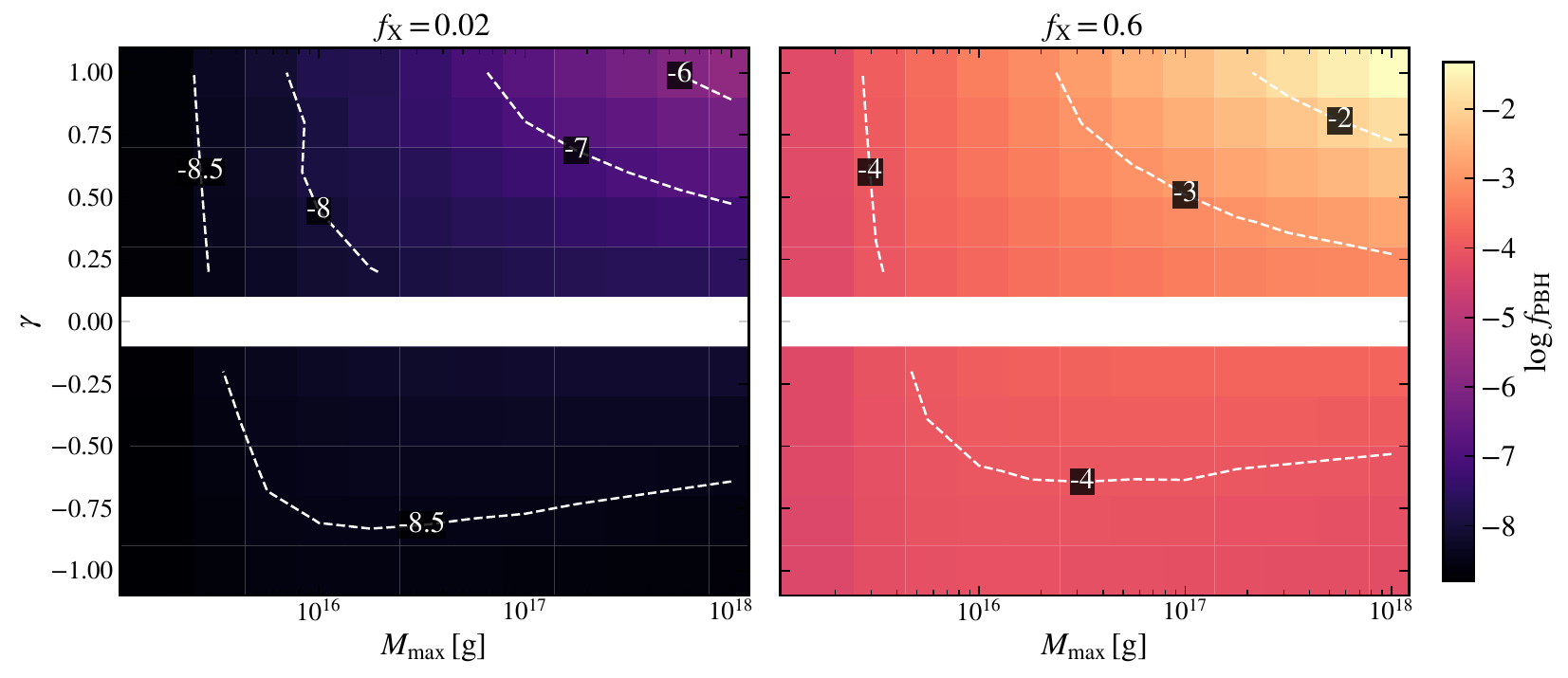}
\caption{Projected $2\sigma$ upper limits on the fraction of dark matter in the form of PBHs $f_{\rm PBH}$ for the power-law mass function. The minimum PBH mass is fixed at $M_{\rm min}=10^{15}\,\mathrm{g}$. The case $\gamma=0$, corresponding to PBH formation in a matter-dominated Universe, is not included in this work and is therefore left blank. The left and right panels correspond to the weak and strong astrophysical X-ray heating scenarios with $f_{\rm X}=0.02$ and $0.6$, respectively. The color scale indicates the projected upper limit on $f_{\rm PBH}$, with larger values indicating weaker constraints. 
}
\label{fig:powerlaw_minfixed}
\end{figure*}

\begin{figure*}[!htbp]
\centering
\includegraphics[width=\textwidth]{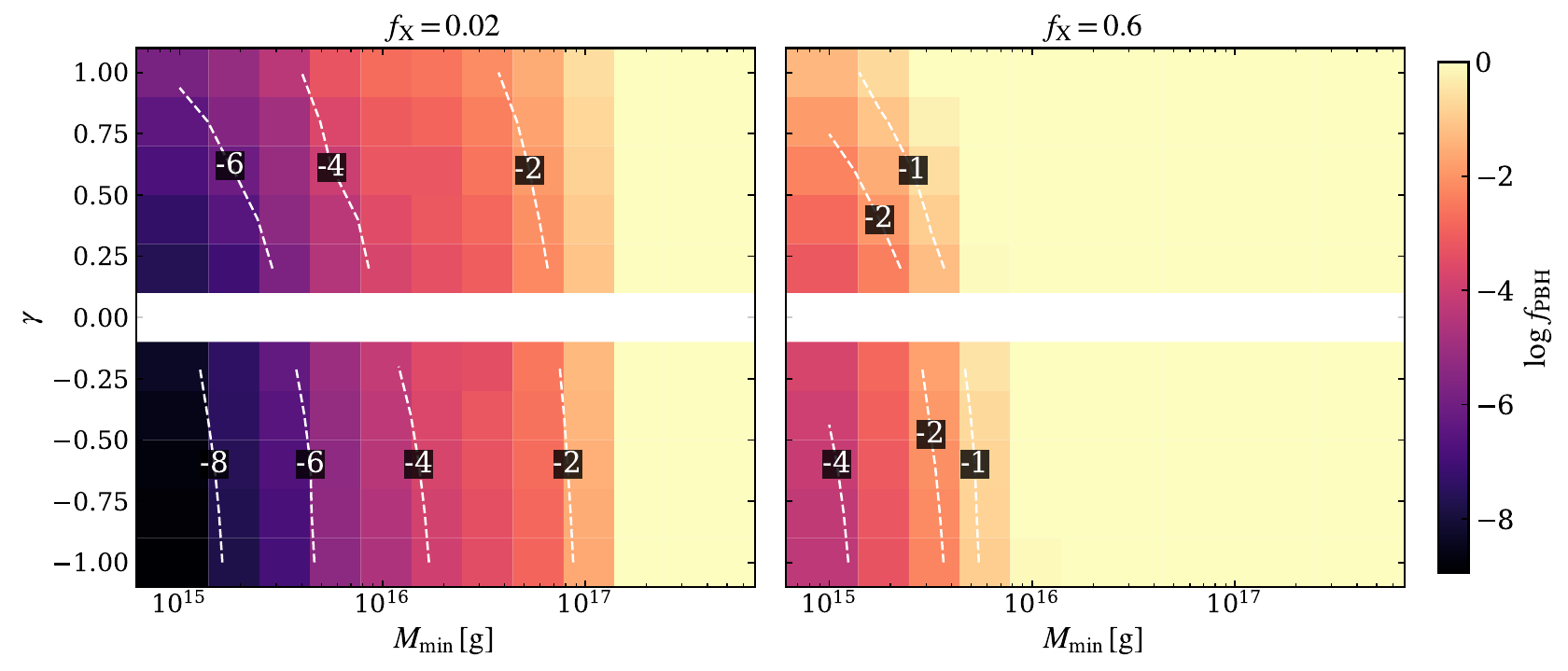}
\caption{Projected $2\sigma$ upper limits on the fraction of dark matter in the form of PBHs $f_{\rm PBH}$ for the power-law mass function derived from the 21-cm forest 1D power spectrum expected for SKA-Low AA$^\ast$. The maximum PBH mass is fixed at $M_{\rm max}=10^{18}\,\mathrm{g}$. The case $\gamma=0$, corresponding to PBH formation in a matter-dominated Universe, is not included in this work and is therefore left blank. The left and right panels correspond to the weak and strong astrophysical X-ray heating scenarios with $f_{\rm X}=0.02$ and $0.6$, respectively. The color scale indicates the projected upper limit on $f_{\rm PBH}$, with larger values indicating weaker constraints.}
\label{fig:powerlaw_maxfixed}
\end{figure*}

The results for the power-law mass function are summarized in Figs.~\ref{fig:powerlaw_gamafixed}--\ref{fig:powerlaw_maxfixed}. Since this model is characterized by three parameters, $M_{\rm min}$, $M_{\rm max}$, and $\gamma$, we present three sets of two-dimensional constraints obtained by fixing one parameter while varying the other two. The case $\gamma=0$, corresponding to PBH formation in the matter-dominated era, requires a separate treatment and is therefore not considered here. Among the three parameters, $M_{\rm min}$ has by far the largest impact on the projected constraints because it directly determines the abundance of the lightest PBHs, which dominate the Hawking radiation. For $M_{\rm min}\sim10^{15}\,{\rm g}$ and weak astrophysical heating ($f_{\rm X}=0.02$), the projected limits reach $f_{\rm PBH}\lesssim 1.1\times10^{-9}$ for $\gamma<0$ and remain below $1.6\times10^{-6}$ even for $\gamma>0$. These limits degrade to approximately $4.9\times10^{-5}$ and $4.5\times10^{-2}$, respectively, when $f_{\rm X}=0.6$. By comparison, $M_{\rm max}$ has only a modest influence except when $\gamma$ approaches unity, where the high-mass end contributes more significantly to the overall PBH abundance. 

\section{Conclusions}
\label{sec:conclusions}

In this work, we have investigated the capability of future 21-cm forest 1D power spectrum  observations to constrain PBHs, with particular emphasis on extended mass functions in the low-mass window. We incorporated energy injection from PBH Hawking radiation into simulations of the thermal history of the IGM and calculated the resulting 21-cm forest 1D power spectrum. We considered three representative extended mass functions, namely, the critical-collapse, log-normal, and power-law models, under weak and strong astrophysical X-ray heating scenarios.

Our results demonstrate that future SKA-Low AA$^\ast$ observations have the potential to place stringent constraints on PBHs in the mass range of $10^{15}$--$10^{18}\,\mathrm{g}$. Under weak X-ray heating ($f_{\mathrm{X}}=0.02$), a fiducial 100-hour observation of a single radio-loud background source at $z=9$, can achieve a projected $2\sigma$ upper limit of $f_{\mathrm{PBH}}\lesssim6.9\times10^{-10}$ at $M_{\mathrm{c}}=10^{15}\,\mathrm{g}$, assuming a narrow log-normal mass function with $\sigma_{\mathrm{c}}=0.01$ to approximate a monochromatic distribution. This sensitivity is potentially more stringent than existing observational constraints in the relevant mass range. However, the constraining power progressively weakens as the astrophysical X-ray heating becomes stronger, indicating that the detectability of the PBH-induced heating signature depends sensitively on the thermal state of the IGM.

We further find that the shape of the PBH mass function can significantly affect the projected constraints, leading to distinct and sometimes non-trivial parameter dependences. For the critical-collapse model, the extended mass function yields tighter constraints than the monochromatic benchmark over the mass range of approximately $2\times10^{15}$--$10^{17}\,\mathrm{g}$, owing to the contribution from its low-mass tail. For the log-normal model, the dependence of the constraints on the distribution width $\sigma_{\mathrm{c}}$ is non-monotonic in part of the parameter space: the constraints first become tighter and then weaken as $\sigma_{\mathrm{c}}$ increases. For the power-law model, the constraints systematically weaken as the power-law index $\gamma$ increases from $-1$ to $1$. Since $\gamma=-2w/(1+w)$, where $w$ is the equation-of-state parameter of the Universe at the time of PBH formation, this behavior indicates that the radiation-dominated formation scenario ($w=1/3$, corresponding to $\gamma=-1/2$) leads to stronger constraints than other scenario. These results demonstrate that the constraints on PBH abundance depend not only on the characteristic mass but also sensitively on the shape of the mass distribution and, consequently, on the underlying formation scenario.

Finally, our results highlight astrophysical X-ray heating during reionization as a major source of uncertainty in constraining PBHs through their Hawking radiation signatures. Strong X-ray heating can substantially weaken the distinctive heating signature induced by PBHs and reduce the sensitivity of the 21-cm forest 1D power spectrum to their abundance. If the X-ray heating is sufficiently strong, the 21-cm forest absorption signal itself may become difficult to detect, making it challenging to obtain meaningful constraints on PBHs. Therefore, a reliable understanding of the thermal evolution of the IGM and the associated astrophysical heating processes is essential for 21-cm forest observations.

In addition, PBH formation scenarios relevant to the mass range considered here may be accompanied by scalar-induced gravitational waves, whose characteristic frequencies depend on the primordial perturbation scales associated with PBH formation, as well as the formation history and the post-inflationary expansion scenario. For $M_{\mathrm{PBH}}\sim10^{15}$--$10^{18}\,\mathrm{g}$, the associated gravitational-wave signatures can extend from the sub-Hz to the Hz range under suitable formation and expansion histories. Future gravitational-wave observations, together with 21-cm forest measurements, could provide complementary information on the PBH abundance, mass distribution, and formation scenarios. Such multi-probe studies may help connect the thermal signatures of Hawking radiation in the high-redshift IGM with the primordial perturbations responsible for PBH formation. 

\section*{Data Availability Statement}

The data that support the findings of this study are available from the corresponding author upon reasonable request. The numerical simulations and data analysis in this work make use of publicly available software, including \texttt{21cmFAST}~\cite{Mesinger:2010ne} for the simulation of the high-redshift intergalactic medium and \texttt{DarkHistory}~\cite{Liu:2019bbm} for modeling the evolution and deposition of exotic energy injection. The Hawking-radiation spectra of primordial black holes are computed using the publicly available \texttt{BlackHawk}~\cite{Arbey:2019mbc,Auffinger:2020ztk,Arbey:2021mbl,Arbey:2026koc} code.

\section*{Acknowledgments}
This work was supported by the National SKA Program of China (Grants Nos. 2022SKA0110200 and 2022SKA0110203), the National Natural Science Foundation of China (Grants Nos. 12533001, 12575049, and 12473001), the China Manned Space Program (Grant No. CMS-CSST-2025-A02), and the Programme of Introducing Talents of Discipline to Universities (Grant No. B16009). 

\section*{AI Use Disclosure}
OpenAI ChatGPT (GPT-6) was used to assist with manuscript preparation, including debugging non-core computational code (e.g., code for parallelization and plotting), improving the organization and clarity of the text, and refining scientific descriptions. The authors carefully reviewed, edited, and verified all AI-assisted content and take full responsibility for the accuracy, completeness, and scientific conclusions of this paper. 

\bibliography{main}

\end{document}